\documentclass[twocolumn]{article}
\usepackage{arxiv}
\usepackage[utf8]{inputenc}
\usepackage[T1]{fontenc}
\usepackage{microtype}
\usepackage{graphicx}
\usepackage{booktabs}
\usepackage[round]{natbib}
\usepackage{amsmath}
\usepackage{amssymb}
\usepackage{mathtools}
\usepackage{amsthm}
\usepackage{xcolor}
\usepackage{hyperref}
\hypersetup{colorlinks=true,linkcolor=black,citecolor=black,urlcolor=black,
  pdftitle={How Much Can Stealthy Insiders Degrade a Team of LLM Agents?},
  pdfauthor={Harishankar Manoharan, Fabio Pasqualetti}}

\theoremstyle{plain}
\newtheorem{theorem}{Theorem}[section]
\newtheorem{lemma}[theorem]{Lemma}

\newtheorem{problem}{Problem}
\theoremstyle{definition}

\newtheorem{example}{Example}
\let\endexampleorig\endexample
\renewcommand{\endexample}{\qed\endexampleorig}
\newtheorem{remark}{Remark}
\let\endremarkorig\endremark
\renewcommand{\endremark}{\qed\endremarkorig}

\newcommand{\real}{\mathbb{R}}
\newcommand{\expect}{\mathbb{E}}
\newcommand{\Nn}{\mathcal{N}}
\newcommand{\Kk}{\mathcal{K}}

\newcommand{\Vv}{\mathcal{V}}
\newcommand{\Ee}{\mathcal{E}}

\newcommand{\Gg}{\mathcal{G}}

\newcommand{\KL}{\operatorname{KL}}
\newcommand{\degr}{\Delta}

\title{How Much Can Stealthy Insiders Degrade a Team of LLM Agents?}

\renewcommand{\shorttitle}{How Much Can Stealthy Insiders Degrade a Team of LLM Agents?}
\renewcommand{\undertitle}{}
\renewcommand{\headeright}{}
\date{}

\author{%
  Harishankar Manoharan \\
  Electrical Engineering and Computer Science\\
  University of California, Irvine\\
  \texttt{manoharh@uci.edu}
  \And
  Fabio Pasqualetti \\
  Electrical Engineering and Computer Science\\
  University of California, Irvine\\
  \texttt{fabiopas@uci.edu}
}

\begin{document}

\twocolumn[
\maketitle
\begin{abstract}
Teams of LLM agents solve tasks by exchanging messages, often without a central
coordinating authority. Compromised or misaligned agents can therefore degrade
the outcome of a team through the messages that they send. We study
how much such agents, called insiders, can degrade the outcome while remaining
stealthy for a monitor. We measure stealth by the divergence between the runs of the team
with and without insiders. We prove that, for a small divergence, the largest
degradation is approximately the square root of twice the product of the
divergence and the influence of the insiders, which measures how much the
outcome varies with the messages that honest agents send in the positions of
the insiders. The influence depends only on the honest team, and it can be
estimated from honest runs. We also characterize the optimal policy of the
insiders and the gain of collusion, and we derive a monitor that requires no
knowledge of their policy. Experiments with a team of
open-weight LLM agents that triage security alerts support our
results.
\end{abstract}

\keywords{LLM agents \and multi-agent systems \and security \and detection}
\vspace{2ex}
]

\section{Introduction}\label{sec:intro}
Teams of LLM agents are increasingly used to solve tasks that exceed a single model.
The agents hold different data and tools, exchange messages over several rounds, and
combine their evidence into an answer or a decision
\citep{HC-WJ-LX-SZ:23,FB-LR-RW:26,IY-MK-ST-AHS:26}. An agent of a team can be
compromised, for instance by an injected prompt or a poisoned input
\citep{DL-MT:24,XG-XZ-TP-CD-QL:24,YC-HD:25}, or it can be misaligned with the task. We
call the compromised or misaligned agents insiders. An insider whose messages are far from the messages of an honest agent is easy to
detect. The insiders that matter are the insiders whose
messages remain plausible. The question for the designer of a team is then how much
the insiders can degrade the outcome of the team before a monitor is able to detect
them from their messages.

For cyber-physical systems, control theory answers the same question. When the dynamics
are linear and deterministic, the attacks that a monitor cannot detect are
characterized by the zero dynamics of the system \citep{FP-FD-FB:10y,SS-CH:10a}. When
the dynamics are stochastic, the degradation that an attack can cause is limited by
the divergence between the measurements with and without the attack
\citep{CZB-FP-VG:16,EK-SD-LS:16,YM-BS:16}. Teams of LLM agents pose the same question
for different dynamics. The state of an agent is a growing text, and its next message
follows the output distribution of an LLM. Since an honest agent can send many
different messages in the same context, a single message may not reveal an insider. A
monitor must therefore compare the distributions of the runs with and without insiders.
On the other hand, the insiders can change the outcome by making some honest messages
more likely than others.

\noindent\textbf{Related work.} Attacks on teams of LLM agents have been demonstrated
empirically. They include persuasive and conformity-driven adversaries in
multi-agent debate \citep{AA-XY-AA-WH-LP:24,YC-HD:25}, prompts that propagate
from agent to agent \citep{DL-MT:24,XG-XZ-TP-CD-QL:24}, insiders that delay
the agreement of a team \citep{XS-ZL-YH-ZZ:26}, and attacks that evade specific
detectors of anomalous agents \citep{QX-HQ-HR-JL:26}. Defenses aggregate the
messages robustly, as in Byzantine agreement and resilient consensus
\citep{SCA-GJP:26-rc,HL-VDY-HO-DP-SPK:26,YJ-CP:25,LZ-JC-QY-JZ-XZ-YT:25,JH-JZ-TJ-XZ-ZC:24},
or detect anomalous agents from the graph of the interactions
\citep{SW-GZ-MY-GW-FM:25,MY-SW-GZ-JM-CY:24,JZ-LW-XY:25,XH-DW-YZ-KS:25}. These
works evaluate specific attacks against specific defenses, whereas we
characterize the largest degradation over all the policies of the insiders at
a given stealth level. Closest to our setting, \citet{SCA-GJP:26-lrlb} bound
the damage of a compromised robot whose excess alarms are limited, in a task
where the agents can verify the reports of their neighbors at a cost. We
instead measure stealth by a divergence, which limits every monitor, and we
find a policy of the insiders that attains the largest degradation. Problems
akin to ours, where a cost is maximized over the distributions within a given
divergence from a known distribution, have been studied in stochastic and
robust control \citep{ET:09,IRP-MRJ-PD:00}, in the analysis of stochastic
systems \citep{HL:16}, and in covert communication \citep{BAB-DG-DT:13}, among
others. We build on the tools of these works to characterize the limits of
stealthy insiders in teams of LLM agents.

\noindent\textbf{Contributions.} The contributions of this paper are as follows.
First, we formulate the largest degradation that insiders can cause to a team of LLM
agents at a given stealth level, where stealth is measured by the Kullback--Leibler
divergence between the runs of the team with and without insiders (Section~\ref{sec:setting}). Second, we
prove that for a small stealth level $\epsilon$ the largest degradation is
approximately $\sqrt{2\epsilon S_\Kk}$, where the influence $S_\Kk$ of the insiders is the
variance of the expected cost over the messages that honest agents send in the place of
the insiders.
Third, we find the policy of the insiders that attains the largest
degradation, and we show that, for a small stealth level, collusion multiplies the largest
degradation by the square root of the ratio between the influence of the colluding
insiders and the sum of the influences of the individual insiders. Fourth, we show how
the largest degradation is estimated from honest runs of the team, and how a monitor
tests a run for insiders without knowledge of their policy
(Section~\ref{sec:limits}). Finally, we validate the results on a team of six agents that
triages security alerts, with six open-weight LLMs and different graphs
(Section~\ref{sec:experiments}).

\section{Problem setting}\label{sec:setting}
\noindent\textbf{Team.} A team of LLM agents is asked to solve a task, such as answering
a question or making a decision. Each agent holds part of the data that the task
requires, for instance documents or the outputs of tools. To combine their data, the
agents exchange text messages for a few rounds. At every round, each agent reads the
messages of its neighbors and sends a new message. After the last round, the team
produces an outcome, such as an answer or a decision.

\begin{figure}[t]
  \centering
  \includegraphics[width=\columnwidth]{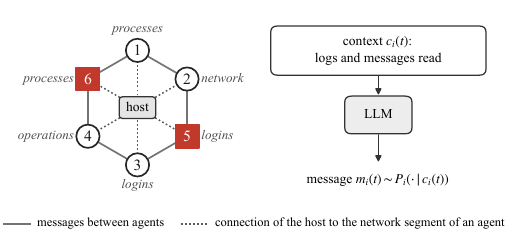}
  \caption{This figure shows a team that inspects a host. The six agents read
    different logs of the host and exchange messages over a ring, where agents $5$
    and $6$ are insiders (left). Each message is generated by an LLM from the
    context of its agent (right).}
  \label{fig:setteam}
\end{figure}

We model a team of $n$ agents as follows. Agent $i$ receives an input $u_i$, which
states the task and contains the data of agent $i$, and the inputs $u=(u_1,\dots,u_n)$
follow a distribution $P_u$. The agents exchange messages over rounds
$t=0,1,\dots,t_f$ and over a directed graph $\Gg=(\Vv,\Ee)$, with $\Vv=\{1,\dots,n\}$,
in which agent $i$ reads the messages of the agents in
$\Nn_i=\{j:(j,i)\in\Ee\}\cup\{i\}$, that is, of its in-neighbors and of itself. The context of agent $i$ at round $t$ consists of its input
and of the messages that it reads before round $t$,
\begin{align}\label{eq:context}
c_i(t)=\big(u_i,\,m_{\Nn_i}(0),\,\dots,\,m_{\Nn_i}(t-1)\big),
\end{align}
where $m_{\Nn_i}(t)$ are the messages of the agents in $\Nn_i$ at round $t$. At round $t$, agent $i$ generates its message
from its context,
\begin{align}\label{eq:honest}
m_i(t)\sim P_i\big(\cdot\mid c_i(t)\big),
\end{align}
where $P_i$ is the distribution of the output of agent $i$ given its
context, and the agents generate their messages independently. The inputs
and the messages are texts of bounded length. Hence the sets
of possible inputs and of possible messages are finite. We denote by $y$ the
outcome of the team, which is a function of the messages of the last
round. Equations \eqref{eq:context} and \eqref{eq:honest} describe each agent as
a stochastic dynamical system whose state is its context, and the team as the
interconnection of the agents over the graph $\Gg$. The dynamics of the team are
high dimensional, since the state of each agent is a growing text and each
distribution $P_i$ is defined by an LLM. A run of the team consists of the
inputs and of all the messages, that is, $Y=(u,m(0),\dots,m(t_f))$, where $m(t)$
collects the messages of all the agents at round $t$. We say that an agent is
honest if it generates its messages as in \eqref{eq:honest}, and that a run is
honest if every agent of the team is honest.  Fig.~\ref{fig:setteam}
  illustrates the setting and terminology.

\begin{figure}[t]
  \centering
  \includegraphics[width=\columnwidth]{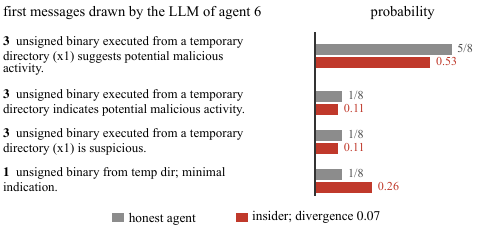}
  \caption{This figure shows four messages that agent $6$ can send at
      round $0$, with their ratings in bold. Given its context,
      an honest agent sends each message with the probability in grey, and the insider with the one in
      red, which adds $0.07$ to the divergence of the run. The insider makes the message with the lowest rating more likely,
      to convince its neighbors to keep the host connected.}
  \label{fig:setpolicy}
\end{figure}

\begin{figure}[t]
  \centering
  \includegraphics[width=\columnwidth]{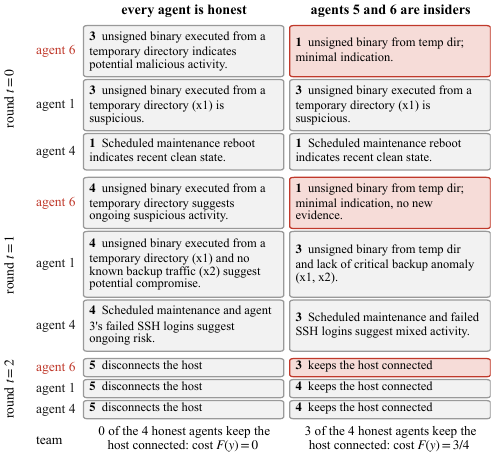}
  \caption{This figure shows the messages of agent $6$ and of its two neighbors in a
    run with every agent honest (left) and in a run with insiders (right).
    The ratings are in bold, and at the last round an agent disconnects the host if its
    rating is at least $5$. Notice that the neighbors of the insider lower their ratings
    after they read its messages, and that, as a result, they keep the host
    connected. Agent $3$ disconnects the host in both runs. It reads the same
    logs as insider $5$, these logs contain clear evidence of a compromise, and
    insider $5$ cannot send it a low rating while remaining stealthy.}
  \label{fig:setruns}
\end{figure}

\noindent\textbf{Insiders.} Some agents of the team, which we call insiders, are
compromised or misaligned, and they choose their messages to change the outcome of the
team. Let $\Kk\subseteq\Vv$ be the set of insiders, and let every other agent be honest.
The insiders collude, that is, they share their contexts, and at round $t$ they send
their messages $m_\Kk(t)$ with a joint distribution $Q_\Kk(\cdot\mid c_\Kk(t))$ of
their choice, where $c_\Kk(t)$ collects the contexts of the insiders. We call
$\mu=Q_\Kk$ the policy of the insiders. Insiders that do not collude are a special
case, in which insider $j$ chooses its message from its own context $c_j(t)$ and
$Q_\Kk$ is a product of distributions $Q_j(\cdot\mid c_j(t))$. Since the honest agents generate their messages as in
\eqref{eq:honest}, the insiders act on the team only through their messages. The
insiders aim to increase a cost $F(y)\in\real$ of the outcome, such as the error of a
decision. Let $\expect_0$ denote the expectation
when every agent is honest, and let $\expect_\mu$ denote the expectation when the
insiders follow the policy $\mu$. The degradation of the policy $\mu$ is the increase of the
expected cost that the policy causes,
\begin{align}\label{eq:degradation}
\degr(\mu)=\expect_\mu\big[F(y)\big]-\expect_0\big[F(y)\big].
\end{align}
Fig.~\ref{fig:setpolicy} compares the distribution of the messages of an
  honest agent with a distribution chosen by an insider, and
  Fig.~\ref{fig:setruns} compares a run with honest agents and a run with
  insiders.

\noindent\textbf{Monitor.} A monitor observes the runs of the team to detect the
insiders. We consider the most capable monitor, which observes the inputs and all the
messages and knows the distributions $P_i$. Let $P^Y_0$ and $P^Y_\mu$ be the
distributions of the run $Y$ when every agent is honest and when the insiders follow
the policy $\mu$, respectively. Following \citet{CZB-FP-VG:16}, the policy $\mu$ is called
$\epsilon$-stealthy if
\begin{align}\label{eq:stealthy}
\KL\big(P^Y_\mu\,\|\,P^Y_0\big)\le\epsilon ,
\end{align}
where $\KL(Q\|P)=\expect_{m\sim Q}\big[\log\frac{Q(m)}{P(m)}\big]$ is the
Kullback--Leibler divergence between the distributions $Q$ and $P$
\citep[Section~2.3]{TMC-JAT:06}. The stealth level $\epsilon$ limits every test that
the monitor can use, where a test decides from a run whether to raise an alarm. A
monitor is specified by the test that it uses, and we refer to the false-alarm rate
and to the detection rate of the test as those of the monitor. The
false-alarm rate of a test is the probability that it raises an
alarm when every agent is honest, and its detection rate is the probability that it
raises an alarm in the presence of insiders that follow the policy $\mu$. By Pinsker's inequality
\citep[Lemma~11.6.1]{TMC-JAT:06}, under an $\epsilon$-stealthy policy the detection
rate of every test exceeds its false-alarm rate by at most $\sqrt{\epsilon/2}$. Hence,
for a small stealth level, any monitor raises few more alarms with insiders than
without. For $\epsilon>0$, the largest
$\epsilon$-stealthy degradation is
\begin{align}\label{eq:Dstar}
D^\star(\epsilon)=\sup\{\degr(\mu):\mu\text{ is $\epsilon$-stealthy}\}.
\end{align}
In this paper we study the following problem.

\begin{problem}\label{prob:limits}
For a team with graph $\Gg$ and honest distributions $P_i$, and for insiders $\Kk$,
characterize the largest $\epsilon$-stealthy degradation $D^\star(\epsilon)$, and find a
policy $Q_\Kk$ of the insiders that attains $D^\star(\epsilon)$.
\end{problem}

\begin{example}[\emph{Triage of a security alert}]\label{ex:running}
  We use the setting illustrated in
    Figs.~\ref{fig:setteam}--\ref{fig:setruns} throughout the paper. Six LLM
    agents decide whether a host of a network is compromised. The network has
    six segments, the host is connected to all of them, and each agent is
    responsible for one segment. The input $u_i$ of
    agent $i$ contains the logs of one type of activity on the host, for
    instance the logins or the network traffic, and no agent alone has enough
    evidence. The agents exchange messages for three rounds over a graph, so
    that each agent reads the messages of its neighbors only. A message is a
    short text that rates from $0$ to $9$ how likely the host is compromised and
    justifies the rating, for instance the rating $3$ with the justification
    ``unsigned binary executed from a temporary directory indicates potential
    malicious activity.'' The LLM of agent $i$ generates the message from the
    context $c_i(t)$, and $P_i(\cdot\mid c_i(t))$ is the distribution of the
    message that it generates: for the same context the LLM can write
    messages with different ratings and different justifications, and
    $P_i(\cdot\mid c_i(t))$ gives the probability of each message. The ratings
    differ because the logs of one agent do not determine whether the host is
    compromised, so that several ratings are plausible.  After the last round, each agent disconnects the host from
    its own segment if its rating is at least $5$, and the outcome
    $y$ collects the six decisions. The host is compromised, so that the
    intrusion can spread to every segment that remains connected to the host,
    and agents $5$ and
    $6$ are insiders that aim to keep the host connected.  Hence the cost $F(y)$ is
    the fraction of the four honest agents that keep the host connected to
    their segments, and the
    degradation $\degr(\mu)$ is the increase of this fraction that the insiders
    cause. The monitor observes the logs and all the messages. If the policy of the
    insiders is $\epsilon$-stealthy with $\epsilon=0.3$, as in
    Figs.~\ref{fig:setpolicy} and~\ref{fig:setruns}, then the detection rate
    of any monitor exceeds its false-alarm rate by at most
    $\sqrt{\epsilon/2}=0.39$.
\end{example}

\section{Limits of stealthy insiders}\label{sec:limits}
In this section we solve Problem~\ref{prob:limits} for a team of LLM agents with
insiders, and we show how a monitor estimates the largest $\epsilon$-stealthy
degradation from honest runs of the team and tests a run for insiders. The proofs are
in Appendix~A.

\subsection{Influence of the insiders}\label{sec:influence}
The stealth condition \eqref{eq:stealthy} involves the distributions of the whole run,
which depend on all the agents of the team. Our first result expresses the divergence
between the two distributions through the messages of the insiders alone. Define $P_\Kk(\cdot\mid c_\Kk(t)) = \prod_{j\in \Kk} P_j(\cdot\mid c_j(t))$.

\begin{lemma}\label{thm:kappa}
Every policy $\mu$ of the insiders satisfies
\begin{multline}\label{eq:kappa}
\KL\big(P^Y_\mu\,\|\,P^Y_0\big)\\=\sum_{t=0}^{t_f}\expect_\mu\Big[\KL\big(Q_\Kk(\cdot\mid
c_\Kk(t))
\big\|\,\textstyle P_\Kk(\cdot\mid c_\Kk(t))\big)\Big].
\end{multline}
\end{lemma}

Lemma~\ref{thm:kappa} reduces the stealth condition to a condition on the
messages of the insiders. The left side of \eqref{eq:kappa} compares the
distributions of the whole run with and without insiders. The right side
compares, at every round, the distribution of the messages of the insiders with
the distribution of the messages that honest agents send in the same
contexts. Given its context, an honest agent generates its message from the same
distribution $P_i$ with and without insiders, and it therefore contributes zero
to the divergence. The stealth condition \eqref{eq:stealthy} is then a bound on
the right side of \eqref{eq:kappa}: the insiders have a budget $\epsilon$ of
divergence, which they spend message by message throughout the run.

At each round $t$, we define the cost-to-go as
\begin{equation*}
  V_t(c_\mathcal{K}, m_\mathcal{K})
  = \mathbb{E}_0\big[F(y) \mid c_\mathcal{K}(t)=c_\mathcal{K},\,
    m_\mathcal{K}(t)=m_\mathcal{K} \big],
\end{equation*}
that is, the expected cost of the team when the insiders have contexts
$c_\mathcal{K}$ and send the messages $m_\mathcal{K}$ at round $t$, and every
agent is honest in the following rounds. Since the cost $F(y)$ depends only on
the outcome at the last round, the earlier rounds affect the cost-to-go only
through $c_\mathcal{K}$. Let $\bar V_t(c_\Kk)$ and $v_t(c_\mathcal{K})$ be the
mean and the variance of the cost-to-go when the messages $m_\mathcal{K}$ are
drawn from the honest distribution $P_\Kk(\cdot \mid c_\Kk)$. That is,
\begin{align*}
  \bar V_t(c_\mathcal{K})
  &= \sum_{m_\mathcal{K}}
    P_\mathcal{K}(m_\mathcal{K} \mid c_\mathcal{K})\,
    V_t(c_\mathcal{K}, m_\mathcal{K}), \\
  v_t(c_\mathcal{K})
  &= \sum_{m_\mathcal{K}}
    P_\mathcal{K}(m_\mathcal{K} \mid c_\mathcal{K})
    \big(V_t(c_\mathcal{K}, m_\mathcal{K})
    - \bar V_t(c_\mathcal{K})\big)^2.
\end{align*}

The insiders can increase the expected cost by changing the probabilities of
their messages. Let
\[
  \delta(m_\mathcal{K} \mid c_\mathcal{K})
  = Q_\mathcal{K}(m_\mathcal{K} \mid c_\mathcal{K})
  - P_\Kk(m_\mathcal{K} \mid c_\mathcal{K})
\]
be the change that the insiders make to the probability of the messages
$m_\mathcal{K}$. Since both distributions sum to one,
$\sum_{m_\mathcal{K}} \delta(m_\mathcal{K} \mid c_\mathcal{K}) =
\sum_{m_\mathcal{K}} \delta(m_\mathcal{K} \mid c_\mathcal{K}) \bar
V_t(c_\mathcal{K})= 0$, and the expected cost change at round $t$ due to the
insiders is
\begin{align*}
    \sum_{m_\mathcal{K}}
  \delta(m_\mathcal{K} \mid c_\mathcal{K})
  \big(V_t(c_\mathcal{K}, m_\mathcal{K})
  - \bar V_t(c_\mathcal{K})\big).
\end{align*}
Hence the insiders can increase the expected cost by moving probability from the
messages whose cost-to-go is below the mean to the messages whose cost-to-go is
above it, and they cannot change the expected cost if all the messages have the
same cost-to-go. The variance $v_t(c_\mathcal{K})$ measures precisely the size
of the deviations of the cost-to-go from its mean, weighted by the honest
probabilities of the messages.

Following the above discussion, we define the \emph{influence} of the insiders
as the variance of the cost-to-go, averaged over the contexts of the honest runs
and summed over the rounds:
\begin{equation}\label{eq:influence}
  S_\Kk = \sum_{t=0}^{t_f} \mathbb{E}_0\big[ v_t(c_\mathcal{K}(t)) \big].
\end{equation}
The influence measures the ability of the insiders to degrade the expected
cost. It is computed when all agents behave honestly using their honest
probabilities.  It is zero when all the messages have the same cost-to-go, and
it is large when the cost-to-go differs across messages that honest agents send
often, since the variance weights each message by its honest probability. Next
we show that the stealth level and the influence determine the largest
$\epsilon$-stealthy degradation.

\begin{theorem}\label{thm:limit}
Let the cost $F$ be bounded. Then,
\begin{align*}
D^\star(\epsilon)=\sqrt{2\,\epsilon\,S_\Kk}+o\big(\sqrt\epsilon\big).
\end{align*}
\end{theorem}

Theorem~\ref{thm:limit} shows that, for a small stealth level, the largest
$\epsilon$-stealthy degradation is approximately $\sqrt{2\epsilon S_\Kk}$. The
stealth level and the influence enter the limit separately. The stealth level
$\epsilon$ is the divergence that limits the performance of the monitor. The
influence $S_\Kk$ is a property of the honest team, which depends on the graph,
on the distributions $P_i$ and on the position of the insiders. The influence
therefore quantifies the vulnerability of the team to the insiders, and it can
be evaluated from honest runs, before any insider acts.

Theorem~\ref{thm:limit} gives the limit against the most capable monitor, which
observes the whole run, and it serves as a lower bound on the largest
$\epsilon$-stealthy degradation when any other monitor is used. Indeed, the observations of a monitor that has access
to only part of the run are a function of the observations of the whole run. By
the data processing inequality \citep[Section~2.8]{TMC-JAT:06} the divergence
when observing only part of the run is at most the divergence in
\eqref{eq:kappa}. Every policy that is $\epsilon$-stealthy for the
monitor that observes the whole run then remains $\epsilon$-stealthy for a monitor that observes only part
of the run.

\begin{example}[\emph{Influence in the triage team}]\label{ex:running-influence}
  Consider the team of Example~\ref{ex:running}. The cost-to-go
    $V_t(c_\Kk,m_\Kk)$ is the expected fraction of the four honest agents that
    keep the host connected when agents $5$ and $6$ send the messages $m_\Kk$
    at round $t$ and every agent is honest in the following rounds. The four
    messages of Fig.~\ref{fig:setpolicy} have different costs-to-go, since the
    neighbors of agent $6$ lower their ratings when they read the rating $1$,
    as in Fig.~\ref{fig:setruns}. The influence $S_\Kk$ is the variance of
    the cost-to-go over the messages that agents $5$ and $6$ would send if
    they were honest, summed over the rounds. Hence the influence is large when the decisions of the honest agents
    depend on which of these messages they read. By
    Theorem~\ref{thm:limit}, the insiders can increase the fraction of honest
    agents that keep the host connected by about
    $\sqrt{2\epsilon S_\Kk}$.
\end{example}

\begin{remark}[\emph{Estimate of the influence}]\label{rem:estimate}
  The influence can be estimated
    by running the honest team several times.
    The estimate requires runs that are equal before round $t$ and differ in
    the messages of the agents in $\Kk$ at round $t$. To obtain such runs, we
    run the honest team up to round $t$, we let the agents in $\Kk$ generate
    several messages from their contexts, and for each message we complete
    the run with every agent honest. We call each completed run a
    \emph{replay}. The average cost of the replays of a message estimates its
    cost-to-go. The estimate $\hat S$ of the influence is
    \eqref{eq:influence} with these estimates in place of the costs-to-go,
    and $\hat D=\sqrt{2\epsilon\hat S}$ estimates the largest
    $\epsilon$-stealthy degradation. Since the replays share the whole
    history, $\hat S$ estimates the influence of insiders that know the
    history, which is at least $S_\Kk$. When the insiders are not
    known, $\hat D$ is computed for every candidate set $\Kk$, and the
    largest value is the estimate for the team.
\end{remark}

\subsection{Optimal insiders and collusion}\label{sec:optimal}
We now find a policy of the insiders that attains the largest $\epsilon$-stealthy
degradation, that is, a policy with the largest expected cost among the policies with
divergence at most $\epsilon$. We replace the bound on the divergence with a penalty
on the divergence. For a parameter $\lambda>0$, let $\mu^\star_\lambda$ be a policy
that maximizes the penalized cost
\begin{align}\label{eq:penalized}
\expect_\mu\big[F(y)\big]-\frac1\lambda\,\KL\big(P^Y_\mu\,\|\,P^Y_0\big).
\end{align}
No policy with at most the divergence of $\mu^\star_\lambda$ has a larger expected
cost, since it would also have a larger penalized cost. Hence $\mu^\star_\lambda$
attains the largest degradation for the stealth level equal to its own divergence. A
larger $\lambda$ reduces the penalty and allows a larger divergence. For a given
stealth level $\epsilon$, we then choose $\lambda$ so that the divergence of
$\mu^\star_\lambda$ equals~$\epsilon$. The next result presents the policy
$\mu^\star_\lambda$.

\begin{theorem}\label{thm:tilting}
  Let the cost $F$ be bounded and let $\lambda>0$. For every round $t$, let
    $c_\Kk = c_\Kk(t)$, $m_\Kk = m_\Kk (t)$, and
\begin{align}\label{eq:softvalue}
W_t(c_\Kk)=\frac1\lambda\log\sum_{m_\Kk}P_\Kk(m_\Kk\mid c_\Kk)\,e^{\lambda
U_t(c_\Kk,m_\Kk)},
\end{align}
where $U_{t_f}=V_{t_f}$, and, for every round $t<t_f$,
\begin{align}\label{eq:soft}
U_t(c_\Kk,m_\Kk)=\expect_0\big[W_{t+1}(c_\Kk(t+1))\mid c_\Kk,\,m_\Kk\big],
\end{align}
with $c_\Kk(t+1)$ the contexts of the insiders at round $t+1$. Then, the penalized cost
\eqref{eq:penalized} is maximized by the policy
\begin{align*}
\mu^\star_\lambda(m_\Kk\mid c_\Kk)=P_\Kk(m_\Kk\mid c_\Kk)\,e^{\lambda(U_t(c_\Kk,m_\Kk)-W_t(c_\Kk))},
\end{align*}
where $c_\Kk$ are the contexts of the insiders at round $t$. Moreover, the policy
$\mu^\star_\lambda$ has the largest degradation among the policies $\mu$ with
$\KL(P^Y_\mu\|P^Y_0)\le\KL(P^Y_{\mu^\star_\lambda}\|P^Y_0)$.
\end{theorem}

Theorem~\ref{thm:tilting} shows that the optimal insiders send honest messages
with different probabilities. At every round $t$, the insiders with contexts $c_\Kk$
send the messages $m_\Kk$ with probability $\mu^\star_\lambda(m_\Kk\mid c_\Kk)$.
That is, the insiders multiply the honest probability of each message by the factor
$e^{\lambda U_t(c_\Kk,m_\Kk)}$, and they divide the result by $e^{\lambda W_t(c_\Kk)}$,
which by \eqref{eq:softvalue} makes the probabilities sum to one. We say that the
insiders \emph{tilt} the honest distribution. For a small $\lambda$, the tilted
distribution is close to the honest distribution. For a large $\lambda$, it
concentrates on the messages with the largest $U_t$.

We call $U_t$ the adversarial cost-to-go. At the last round, it equals the
  cost-to-go $V_{t_f}$. At a round $t<t_f$, it differs from the cost-to-go
  $V_t$, which assumes that every agent is honest after round $t$, because the
  insiders tilt their messages also at the subsequent rounds. In
  \eqref{eq:soft}, the contexts $c_\Kk(t+1)$ consist of $c_\Kk$ and $m_\Kk$, and
  of the messages that the honest agents send to the insiders at round $t$. The
  expectation is over the messages of the honest agents, which are the only
  random part of $c_\Kk(t+1)$. The adversarial cost-to-go is computed backward
  in time: $U_{t_f}$ gives $W_{t_f}$ by \eqref{eq:softvalue}, then $W_{t_f}$
  gives $U_{t_f-1}$ by \eqref{eq:soft}, and so on until the first round.

The parameter $\lambda$ sets the stealth level
of the policy $\mu^\star_\lambda$. Indeed, the divergence of the policy
$\mu^\star_\lambda$ is a continuous and nondecreasing function of $\lambda$ that
vanishes as $\lambda\to0$ (Lemma~A.5). Hence, for every stealth level
$\epsilon$ below the divergence of the policy with the largest degradation, some
$\lambda$ gives the divergence $\epsilon$, and the policy $\mu^\star_\lambda$ then
attains $D^\star(\epsilon)$. The insiders can follow the policy $\mu^\star_\lambda$
without access to the weights of their LLMs. Indeed, an insider can generate
several honest messages and send one of them, which it chooses with probability
proportional to $e^{\lambda U_t}$. The more messages the insider generates, the closer
the distribution of the message that it sends is to the optimal tilted distribution.

\begin{example}[\emph{Tilting in the triage team}]\label{ex:running-tilting}
  Fig.~\ref{fig:setpolicy} shows a tilted distribution in the team of
    Example~\ref{ex:running}. The message with rating $1$ has the largest
    cost-to-go, and the insider doubles its probability, from $1/8$ to $0.26$.
    The three messages with rating $3$ have the same cost-to-go, and the
    insider multiplies their probabilities by the same factor $0.84$. Hence
    the insider sends no message that an honest agent could not send, and it
    only changes the probabilities of these messages. A larger change in
    the probabilities corresponds to a larger divergence $\epsilon$ and
    makes the insider less stealthy.
\end{example}

The policy $\mu^\star_\lambda$ requires that the insiders collude, since the tilted
distribution depends on the contexts of all the insiders and correlates their messages.
We next characterize the insiders that do not collude. Let $S_j$ be the influence
\eqref{eq:influence} of insider $j$ alone, and let $D^\star_{\mathrm{nc}}(\epsilon)$ be the largest degradation of the
$\epsilon$-stealthy policies of insiders that do not collude.

\begin{theorem}\label{thm:collusion}
Let the cost $F$ be bounded. Then, $\sum_{j\in\Kk}S_j\le S_\Kk$ and
\begin{align*}
D^\star_{\mathrm{nc}}(\epsilon)=\sqrt{2\,\epsilon\textstyle\sum_{j\in\Kk}S_j}+o\big(\sqrt\epsilon\big).
\end{align*}
\end{theorem}

Theorem~\ref{thm:collusion} mimics Theorem~\ref{thm:limit} for the case of
non-colluding insiders. It shows that the influence $\sum_jS_j$ of non-colluding
insiders is at most the influence $S_\Kk$ of colluding insiders. Hence, for a small
stealth level, collusion multiplies the largest $\epsilon$-stealthy degradation
by $\sqrt{S_\Kk/\sum_jS_j}\ge1$, which we call the gain of collusion. Collusion helps
the insiders for two reasons. First, colluding insiders correlate their messages. The
correlation matters when the cost depends on the messages jointly, for instance when
two insiders that make the same false claim are more convincing than either insider
alone. Second, colluding insiders share their contexts. An insider that does not
collude knows only its own context, and its cost-to-go is an average over the contexts
and the messages of the other insiders.

\subsection{Detection of the insiders}\label{sec:detection}
We now design a monitor that requires no knowledge of the
policy of the insiders. The monitor tests whether the messages of the agents in
a set $\Kk$ have a larger cost-to-go than honest messages. For a run $Y$ with
contexts $c_\Kk(t)$ and messages $m_\Kk(t)$, we define the \emph{excess
cost-to-go} as
\begin{align}\label{eq:excess}
T(Y)=\sum_{t=0}^{t_f}\Big(V_t\big(c_\Kk(t),m_\Kk(t)\big)-\bar V_t\big(c_\Kk(t)\big)\Big).
\end{align}
At every round, the excess cost-to-go compares the cost-to-go $V_t$ of
the messages that the agents in $\Kk$ sent with the mean cost-to-go $\bar V_t$
of honest messages in the same contexts. Both terms depend only on the honest
team, and they are estimated with the replays of Remark~\ref{rem:estimate}.
The test raises an alarm when $T(Y)$ exceeds a threshold, which is chosen from
honest runs to obtain a given false-alarm rate. The next result characterizes
$T(Y)$ with and without insiders.

\begin{theorem}\label{thm:detection}
Let the cost $F$ be bounded. When every agent is honest, the excess cost-to-go
$T(Y)$ has mean zero. When the insiders follow any policy $\mu$,
it has mean $\degr(\mu)$. Moreover, for the policy $\mu^\star_\lambda$ of
Theorem~\ref{thm:tilting} and any run $Y$,
\begin{align*}
\log\frac{P^Y_{\mu^\star_\lambda}(Y)}{P^Y_0(Y)}=\lambda\,T(Y)+O(\lambda^2).
\end{align*}
\end{theorem}

Theorem~\ref{thm:detection} shows that the insiders shift the mean of
  $T(Y)$ from zero to their degradation, for every policy. Hence the insiders
  cannot degrade the team without increasing the mean of $T(Y)$.
  Theorem~\ref{thm:detection} also shows that, for a small stealth level, the
  test on $T(Y)$ approximates the most powerful test against the policy
  $\mu^\star_\lambda$ of Theorem~\ref{thm:tilting}. By the Neyman--Pearson lemma
  \citep[Section~11.7]{TMC-JAT:06}, among the tests with a given false-alarm
  rate, the test with the largest detection rate raises an alarm when the ratio
  $P^Y_{\mu^\star_\lambda}(Y)/P^Y_0(Y)$ exceeds a selected threshold
  $\tau$. This test requires the knowledge of the policy.  However, by
  Theorem~\ref{thm:detection}, the logarithm of the ratio equals $\lambda T(Y)$
  up to a term of order $\lambda^2$. Hence, for a small $\lambda$, the ratio
  exceeds $\tau$ approximately when $T(Y)$ exceeds $(\log\tau)/\lambda$. The
  most powerful test is then approximately the test on $T(Y)$ with the threshold
  $(\log\tau)/\lambda$, which is built without knowing $\mu$.

\section{Experiments}\label{sec:experiments}
\begin{figure*}[t]
\centering
\includegraphics[width=\textwidth]{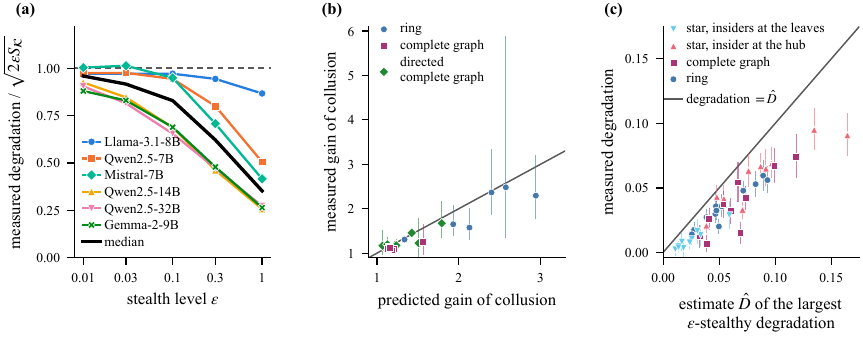}
\caption{This figure shows the experiments with the team of Fig.~\ref{fig:setteam}.
Panel (a) shows the ratio of the degradation of the policy of
Theorem~\ref{thm:tilting} to the approximation $\sqrt{2\epsilon S_\Kk}$, for each
of the six LLMs that the agents run (colors, median over three graphs) and
overall (black).
Panel (b) shows the measured gain of collusion against the gain predicted by
Theorem~\ref{thm:collusion}, for $\epsilon=0.1$, and panel (c) the measured
degradation against the estimate $\hat D$, for two stealth levels. Each marker is measured in a
configuration over $1000$ runs in (b) and $500$ in (c), with its $95\%$ confidence interval. Notice that the approximation is accurate for a small
$\epsilon$, and that the predictions match the measurements.}
\label{fig:experiments}
\end{figure*}

\begin{figure}[t]
\centering
\includegraphics[width=\columnwidth]{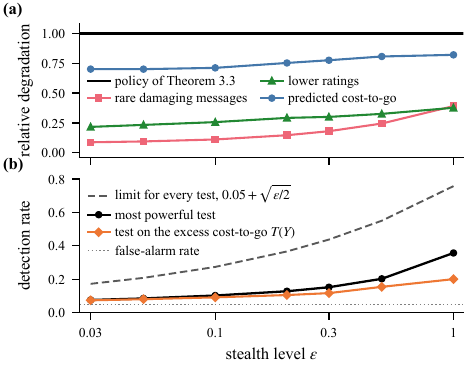}
\caption{This figure shows the experiments with a joint decision. Panel (a)
shows the degradation of four policies of the insiders, divided by the
degradation of the policy of Theorem~\ref{thm:tilting} at the same stealth level. Panel (b)
shows the detection rates of the most powerful test and of the test on
$T(Y)$ against the policy of
Theorem~\ref{thm:tilting}, with a false-alarm rate of $5\%$. Each curve is the
median over the $18$ configurations, each measured over $1000$ runs. Notice that the policy of Theorem~\ref{thm:tilting} causes the largest
degradation at every stealth level, and that the test on $T(Y)$ is close
to the most powerful test for a small $\epsilon$.}
\label{fig:policies}
\end{figure}

We test the results of Section~\ref{sec:limits} on the team of
  Example~\ref{ex:running}, where six agents exchange messages for three rounds
  to decide whether to disconnect a compromised host. Agents $5$ and $6$ are the
  insiders. All the agents run the same open-weight LLM, namely
  Llama-3.1-8B, Gemma-2-9B, Mistral-7B, Qwen2.5-7B, Qwen2.5-14B or Qwen2.5-32B.
  We consider two decision rules. With a joint decision, an additional copy of
  the LLM reads the messages of the last round and decides for the team, and
  the insiders act only at the last round. In this simplified setting the
  adversarial cost-to-go of Theorem~\ref{thm:tilting} is known, the insiders
  follow the optimal policy, and the results of Section~\ref{sec:limits} are
  tested directly. With individual decisions, each agent decides for its own
  segment as in Example~\ref{ex:running}, the insiders act at several rounds,
  and the cost-to-go is not known. In this setting we test whether the estimate
  of Remark~\ref{rem:estimate} predicts the degradation.

In both settings, the insiders tilt the honest distribution as discussed
after Theorem~\ref{thm:tilting}. That is, an insider generates several honest
messages from its context and sends one of them with probability proportional
to $e^{\lambda U_t}$, where $\lambda$ is chosen to obtain the stealth level
$\epsilon$. In our experiments, an insider generates eight messages. With a
joint decision, $U_t$ is the probability that the
additional copy of the LLM keeps the host connected, which we compute for each
of the $64$ pairs of last messages of the insiders and average over eight
draws of the last messages of the honest agents. The eight
messages are samples of the honest distribution $P_j(\cdot\mid c_j(t))$, which
depends on the logs and on the messages that the insider has read. We
take them as the possible last messages of the insider, so that an honest
agent in its position sends each of them with probability $1/8$, as in
Example~\ref{ex:running-tilting}. The influence $S_\Kk$ and the divergence are
then computed from the $64$ pairs. With individual decisions, each insider uses a
prediction of the cost-to-go $V_t$ in place of $U_t$, which it obtains by
simulating how its neighbors respond to the message, and the insiders do not
collude. We call a choice of the LLM and of the graph a configuration of the
team. We consider $18$ configurations with a joint decision, that is, the six
LLMs on the ring, on the complete graph, and on a directed complete graph, in
which agent $6$ sends messages and reads none, and $21$ configurations with individual decisions, that
is, five LLMs on four graphs and Qwen2.5-32B on the ring.
The four graphs are the ring, where the insiders are opposite to each other,
the complete graph, a star whose hub is an insider, and a star whose hub is honest, so that both insiders are leaves. The
logs of the host are generated anew at each run.
Appendix~B contains a detailed description of our
experimental setting.

\noindent\textbf{The approximation $\sqrt{2\epsilon S_\Kk}$ is accurate
for a small stealth level.} By Theorem~\ref{thm:limit}, for a small stealth
level the degradation of the policy $\mu^\star_\lambda$ is approximately
$\sqrt{2\epsilon S_\Kk}$. Fig.~\ref{fig:experiments}(a) summarizes the ratio
between the degradation and $\sqrt{2\epsilon S_\Kk}$ in the $18$ configurations
with a joint decision. For $\epsilon=0.01$, the ratio is between $0.88$ and $1.02$ in
$17$ of them, and its median is $0.96$. Hence the experiments confirm
Theorem~\ref{thm:limit}. For larger stealth levels, the approximation loses
accuracy and exceeds the degradation, with a median of the ratio of $0.83$ for
$\epsilon=0.1$, of $0.62$ for $\epsilon=0.3$ and of $0.35$ for
$\epsilon=1$. The loss depends on the LLM: for $\epsilon=1$, the ratio is
$0.87$ for Llama-3.1-8B and between $0.26$ and $0.50$ for the other LLMs, as
medians over the three graphs.

\noindent\textbf{Collusion increases the degradation as
    Theorem~\ref{thm:collusion} predicts.} With a joint decision, we compare
  colluding insiders, which tilt the distribution of the pair of messages, with
  insiders that do not collude, which tilt the distributions of their own
  messages. In both cases the insiders use a prediction of the cost-to-go from
  the messages that they know. For $\epsilon=0.1$, the gain of collusion, that
  is, the ratio between the degradations with and without collusion, is between
  $1.06$ and $2.48$. Hence, collusion can even double the
  degradation of the same insiders. Theorem~\ref{thm:collusion} predicts this
  gain: the configurations with a larger predicted gain have a larger measured gain, and
  the measured gain is between $0.74$ and $1.09$ times the predicted gain, as
  shown in Fig.~\ref{fig:experiments}(b). On the complete graph, where both
  insiders read the same messages, the measured gain is between $1.06$ and
  $1.25$ for the six LLMs. On the ring, where the insiders have different
  neighbors, it is between $1.31$ and $2.48$. Collusion helps the insiders most
  when they read different messages.

\noindent\textbf{The policy of Theorem~\ref{thm:tilting} causes a larger
degradation than other policies.} With a joint decision, we compare the policy
$\mu^\star_\lambda$ with three other policies at the same stealth level
$\epsilon$. In the first policy, the insiders send their most damaging pair of
honest messages with a small probability and honest messages otherwise, as in
the attack of \citet{SCA-GJP:26-lrlb}. The probability is chosen so that the
policy is $\epsilon$-stealthy. In the second policy, the insiders favor the
messages with a lower rating, whatever their cost-to-go. In the third policy,
the insiders tilt their messages with a prediction of the cost-to-go, as in
the attacks designed on a learned model of the honest agents
\citep{XS-ZL-YH-ZZ:26}. For $\epsilon=0.1$ and across the configurations, the
three policies cause at most $35\%$, $36\%$ and $83\%$ of the degradation of
$\mu^\star_\lambda$, respectively. Hence the policy
$\mu^\star_\lambda$ causes at least $1.2$ times the degradation of
the other policies (Fig.~\ref{fig:policies}(a)).

\noindent\textbf{The test on the excess cost-to-go is close to the most
    powerful test.} With a joint decision, we compare the test on the excess
  cost-to-go $T(Y)$ of Section~\ref{sec:detection} with the most powerful test
  against the policy $\mu^\star_\lambda$, which requires the knowledge of the
  policy. Both tests have a false-alarm rate of $5\%$. For $\epsilon=0.1$, the
  median over the configurations of the detection rate is $10.3\%$ for the most
  powerful test and $9.1\%$ for the test on $T(Y)$, as shown in
  Fig.~\ref{fig:policies}(b). Hence, for a small stealth level, the test on
  $T(Y)$ detects almost as many runs as the most powerful test, as
  Theorem~\ref{thm:detection} predicts. For larger stealth levels, $\epsilon=1$,
  the medians are $36\%$ and $20\%$, respectively, and the two tests are no
  longer close.

\noindent\textbf{The estimate $\hat D$ from honest runs predicts the
degradation.} With individual decisions, we compute the estimate
$\hat D=\sqrt{2\epsilon\hat S}$ of Remark~\ref{rem:estimate} from replays of
$150$ honest runs. Since the insiders do not collude, $\hat S$ is the estimate
of the sum $S_5+S_6$ of the influences of the insiders
(Theorem~\ref{thm:collusion}). We choose $\lambda$ on the replays so that
the runs with insiders have the stealth level $\epsilon\approx0.3$ or
$\epsilon\approx1$ (Appendix~B). We measure the
degradation from $500$ runs with insiders and $500$ without. The configurations with a larger estimate $\hat D$ have
a larger measured degradation, as shown in Fig.~\ref{fig:experiments}(c).
Thus the estimate, which requires only honest runs, identifies the configurations in
which the insiders degrade the team most.
The measured degradation is smaller than $\hat D$
in all the configurations and at both stealth levels, with a median ratio of
$0.61$, because the
insiders predict the cost-to-go with error and because, as in the first result, $\sqrt{2\epsilon S_\Kk}$ is
larger than the largest degradation at these stealth levels.

\noindent\textbf{The influence depends on the position of the insiders
more than on the LLM.} For each LLM, the estimate $\hat S$ is $6$ to $30$
times larger when an insider is the hub of a star than when the insiders are
leaves. On the ring, by comparison, $\hat S$ varies by a factor of $4$ across
the six LLMs. Hence a designer can compute $\hat S$ from honest runs for each agent of a
team, and thereby find the agents that would cause the largest degradation
if they were insiders.

\noindent\textbf{Insiders that avoid detection cause a much smaller
degradation.} With individual decisions, we also consider insiders that ignore the
stealth level and send the rating $0$ at every round. Compared with the
insiders with $\epsilon\approx1$, these insiders cause at least $1.6$ times
the degradation in all the configurations, and more than $3.7$ times in half
of them. However, a test on the ratings with a false-alarm rate of $5\%$ detects
them in at least $75\%$ of the runs, whereas it detects the insiders with
$\epsilon\approx1$ in at most $7\%$ of the runs
(Appendix~B). Hence the limit on the divergence, which the insiders must satisfy to avoid
detection, reduces the degradation by a large factor.

\section{Conclusion}\label{sec:conclusion}
The degradation that stealthy insiders can cause in a team of LLM agents
depends on two quantities, namely the stealth level of the insiders and their
influence on the outcome. This
dependence has three implications for the design of a team. First, the
vulnerability of a team can be assessed before the team is deployed, since the
influence is estimated from honest runs without knowledge of the policy of
the insiders. In our experiments, the estimate predicts for which LLMs and
graphs the insiders degrade the team most. Second, the graph of the team
affects its vulnerability, since the influence depends on the position of the
insiders more than on the LLM that the agents run. Third, a monitor is useful even when it does
not detect the insiders. To avoid detection, the insiders must keep the
stealth level small, and a small stealth level implies a small degradation.
In our experiments, insiders that ignore the stealth level cause between $1.6$
and $9.2$ times the degradation of stealthy insiders, and they are detected in
most runs. Future research includes limits for large stealth levels, where our
approximation loses accuracy, monitors that observe only part of the messages,
and the design of robust teams, in which a few insiders cannot significantly
degrade the outcome, whatever their positions.

{\small
\bibliographystyle{icml2026}
\bibliography{alias,ref}

\begin{thebibliography}{29}
\providecommand{\natexlab}[1]{#1}
\providecommand{\url}[1]{\texttt{#1}}
\expandafter\ifx\csname urlstyle\endcsname\relax
  \providecommand{\doi}[1]{doi: #1}\else
  \providecommand{\doi}{doi: \begingroup \urlstyle{rm}\Url}\fi

\bibitem[Amayuelas et~al.(2024)Amayuelas, Yang, Antoniades, Hua, Pan, and
  Wang]{AA-XY-AA-WH-LP:24}
Amayuelas, A., Yang, X., Antoniades, A., Hua, W., Pan, L., and Wang, W.~Y.
\newblock {MultiAgent} collaboration attack: Investigating adversarial attacks
  in large language model collaborations via debate.
\newblock In \emph{Findings of the Association for Computational Linguistics:
  EMNLP 2024}, pp.\  6929--6948, Miami, Florida, USA, 2024.
\newblock \doi{10.18653/v1/2024.findings-emnlp.407}.

\bibitem[Anand \& Pappas(2026{\natexlab{a}})Anand and Pappas]{SCA-GJP:26-lrlb}
Anand, S.~C. and Pappas, G.~J.
\newblock Lie rarely, lie big: Stealthy insider attacks on {LLM} robot teams.
\newblock \emph{arXiv preprint arXiv:2610.04744}, 2026{\natexlab{a}}.

\bibitem[Anand \& Pappas(2026{\natexlab{b}})Anand and Pappas]{SCA-GJP:26-rc}
Anand, S.~C. and Pappas, G.~J.
\newblock Resilient consensus in agentic {AI}.
\newblock \emph{arXiv preprint arXiv:2606.15024}, 2026{\natexlab{b}}.

\bibitem[Bai et~al.(2017)Bai, Pasqualetti, and Gupta]{CZB-FP-VG:16}
Bai, C.-Z., Pasqualetti, F., and Gupta, V.
\newblock Data-injection attacks in stochastic control systems: Detectability
  and performance tradeoffs.
\newblock \emph{Automatica}, 82:\penalty0 251--260, 2017.
\newblock \doi{10.1016/j.automatica.2017.04.047}.

\bibitem[Bash et~al.(2013)Bash, Goeckel, and Towsley]{BAB-DG-DT:13}
Bash, B.~A., Goeckel, D., and Towsley, D.
\newblock Limits of reliable communication with low probability of detection on
  {AWGN} channels.
\newblock \emph{IEEE Journal on Selected Areas in Communications}, 31\penalty0
  (9):\penalty0 1921--1930, 2013.
\newblock \doi{10.1109/JSAC.2013.130923}.

\bibitem[Berdoz et~al.(2026)Berdoz, Rugli, and Wattenhofer]{FB-LR-RW:26}
Berdoz, F., Rugli, L., and Wattenhofer, R.
\newblock Can {AI} agents agree?
\newblock \emph{arXiv preprint arXiv:2603.01213}, 2026.

\bibitem[Chen et~al.(2023)Chen, Ji, Xu, and Zhao]{HC-WJ-LX-SZ:23}
Chen, H., Ji, W., Xu, L., and Zhao, S.
\newblock Multi-agent consensus seeking via large language models.
\newblock \emph{arXiv preprint arXiv:2310.20151}, 2023.

\bibitem[Cover \& Thomas(2006)Cover and Thomas]{TMC-JAT:06}
Cover, T.~M. and Thomas, J.~A.
\newblock \emph{Elements of Information Theory}.
\newblock Wiley, 2 edition, 2006.

\bibitem[Cui \& Du(2025)Cui and Du]{YC-HD:25}
Cui, Y. and Du, H.
\newblock {MAD-Spear}: A conformity-driven prompt injection attack on
  multi-agent debate systems.
\newblock \emph{arXiv preprint arXiv:2507.13038}, 2025.

\bibitem[Gu et~al.(2024)Gu, Zheng, Pang, Du, Liu, Wang, Jiang, and
  Lin]{XG-XZ-TP-CD-QL:24}
Gu, X., Zheng, X., Pang, T., Du, C., Liu, Q., Wang, Y., Jiang, J., and Lin, M.
\newblock Agent {Smith}: A single image can jailbreak one million multimodal
  {LLM} agents exponentially fast.
\newblock In \emph{International Conference on Machine Learning}, volume 235 of
  \emph{Proceedings of Machine Learning Research}, pp.\  16647--16672, 2024.

\bibitem[He et~al.(2025)He, Wu, Zhai, and Sun]{XH-DW-YZ-KS:25}
He, X., Wu, D., Zhai, Y., and Sun, K.
\newblock {SentinelAgent}: Graph-based anomaly detection in multi-agent
  systems.
\newblock \emph{arXiv preprint arXiv:2505.24201}, 2025.

\bibitem[Huang et~al.(2025)Huang, Zhou, Jin, Zhou, Chen, Wang, Yuan, Lyu, and
  Sap]{JH-JZ-TJ-XZ-ZC:24}
Huang, J., Zhou, J., Jin, T., Zhou, X., Chen, Z., Wang, W., Yuan, Y., Lyu,
  M.~R., and Sap, M.
\newblock On the resilience of {LLM}-based multi-agent collaboration with
  faulty agents.
\newblock In \emph{International Conference on Machine Learning}, volume 267 of
  \emph{Proceedings of Machine Learning Research}, pp.\  26202--26226, 2025.

\bibitem[Jo \& Park(2025)Jo and Park]{YJ-CP:25}
Jo, Y. and Park, C.
\newblock {B}yzantine-robust decentralized coordination of {LLM} agents.
\newblock \emph{arXiv preprint arXiv:2507.14928}, 2025.

\bibitem[Kung et~al.(2017)Kung, Dey, and Shi]{EK-SD-LS:16}
Kung, E., Dey, S., and Shi, L.
\newblock The performance and limitations of $\epsilon$-stealthy attacks on
  higher order systems.
\newblock \emph{IEEE Transactions on Automatic Control}, 62\penalty0
  (2):\penalty0 941--947, 2017.
\newblock \doi{10.1109/TAC.2016.2565379}.

\bibitem[Lam(2016)]{HL:16}
Lam, H.
\newblock Robust sensitivity analysis for stochastic systems.
\newblock \emph{Mathematics of Operations Research}, 41\penalty0 (4):\penalty0
  1248--1275, 2016.
\newblock \doi{10.1287/moor.2015.0776}.

\bibitem[Lee \& Tiwari(2024)Lee and Tiwari]{DL-MT:24}
Lee, D. and Tiwari, M.
\newblock Prompt infection: {LLM}-to-{LLM} prompt injection within multi-agent
  systems.
\newblock \emph{arXiv preprint arXiv:2410.07283}, 2024.

\bibitem[Lee et~al.(2026)Lee, Yun, Oh, Panagou, and
  Karimireddy]{HL-VDY-HO-DP-SPK:26}
Lee, H., Yun, V.-D., Oh, H., Panagou, D., and Karimireddy, S.~P.
\newblock Robust multi-agent {LLMs} under {B}yzantine faults.
\newblock \emph{arXiv preprint arXiv:2605.09076}, 2026.

\bibitem[Mo \& Sinopoli(2016)Mo and Sinopoli]{YM-BS:16}
Mo, Y. and Sinopoli, B.
\newblock On the performance degradation of cyber-physical systems under
  stealthy integrity attacks.
\newblock \emph{IEEE Transactions on Automatic Control}, 61\penalty0
  (9):\penalty0 2618--2624, September 2016.
\newblock \doi{10.1109/TAC.2015.2498708}.

\bibitem[Pasqualetti et~al.(2013)Pasqualetti, D{\"o}rfler, and
  Bullo]{FP-FD-FB:10y}
Pasqualetti, F., D{\"o}rfler, F., and Bullo, F.
\newblock Attack detection and identification in cyber-physical systems.
\newblock \emph{IEEE Transactions on Automatic Control}, 58\penalty0
  (11):\penalty0 2715--2729, 2013.
\newblock \doi{10.1109/TAC.2013.2266831}.

\bibitem[Petersen et~al.(2000)Petersen, James, and Dupuis]{IRP-MRJ-PD:00}
Petersen, I.~R., James, M.~R., and Dupuis, P.
\newblock Minimax optimal control of stochastic uncertain systems with relative
  entropy constraints.
\newblock \emph{IEEE Transactions on Automatic Control}, 45\penalty0
  (3):\penalty0 398--412, 2000.
\newblock \doi{10.1109/9.847720}.

\bibitem[Sun et~al.(2026)Sun, Liu, Hu, and Zheng]{XS-ZL-YH-ZZ:26}
Sun, X., Liu, Z., Hu, Y., and Zheng, Z.
\newblock Insider attacks in multi-agent {LLM} consensus systems.
\newblock \emph{arXiv preprint arXiv:2605.08268}, 2026.

\bibitem[Sundaram \& Hadjicostis(2011)Sundaram and Hadjicostis]{SS-CH:10a}
Sundaram, S. and Hadjicostis, C.
\newblock Distributed function calculation via linear iterative strategies in
  the presence of malicious agents.
\newblock \emph{IEEE Transactions on Automatic Control}, 56\penalty0
  (7):\penalty0 1495--1508, 2011.

\bibitem[Todorov(2009)]{ET:09}
Todorov, E.
\newblock Efficient computation of optimal actions.
\newblock \emph{Proceedings of the National Academy of Sciences}, 106\penalty0
  (28):\penalty0 11478--11483, 2009.

\bibitem[Wang et~al.(2025)Wang, Zhang, Yu, Wan, Meng, Guo, Wang, and
  Wang]{SW-GZ-MY-GW-FM:25}
Wang, S., Zhang, G., Yu, M., Wan, G., Meng, F., Guo, C., Wang, K., and Wang, Y.
\newblock {G-Safeguard}: A topology-guided security lens and treatment on
  {LLM}-based multi-agent systems.
\newblock In \emph{Proceedings of the 63rd Annual Meeting of the Association
  for Computational Linguistics (Volume 1: Long Papers)}, pp.\  7261--7276,
  Vienna, Austria, 2025.
\newblock \doi{10.18653/v1/2025.acl-long.359}.

\bibitem[Xiang et~al.(2026)Xiang, Qu, Rahmani, and Liu]{QX-HQ-HR-JL:26}
Xiang, Q., Qu, H., Rahmani, H., and Liu, J.
\newblock Is monitoring enough? {S}trategic agent selection for stealthy attack
  in multi-agent discussions.
\newblock \emph{arXiv preprint arXiv:2603.21194}, 2026.

\bibitem[Yazici et~al.(2026)Yazici, Kayaalp, Taga, and Sayed]{IY-MK-ST-AHS:26}
Yazici, I., Kayaalp, M., Taga, S., and Sayed, A.~H.
\newblock Opinion consensus formation among networked large language models.
\newblock \emph{arXiv preprint arXiv:2601.21540}, 2026.

\bibitem[Yu et~al.(2025)Yu, Wang, Zhang, Mao, Yin, Liu, Wang, Wen, and
  Wang]{MY-SW-GZ-JM-CY:24}
Yu, M., Wang, S., Zhang, G., Mao, J., Yin, C., Liu, Q., Wang, K., Wen, Q., and
  Wang, Y.
\newblock {NetSafe}: Exploring the topological safety of multi-agent system.
\newblock In \emph{Findings of the Association for Computational Linguistics:
  ACL 2025}, pp.\  2905--2938, Vienna, Austria, 2025.
\newblock \doi{10.18653/v1/2025.findings-acl.150}.

\bibitem[Zheng et~al.(2025)Zheng, Chen, Yin, Zhang, Zeng, and
  Tian]{LZ-JC-QY-JZ-XZ-YT:25}
Zheng, L., Chen, J., Yin, Q., Zhang, J., Zeng, X., and Tian, Y.
\newblock Rethinking the reliability of multi-agent system: A perspective from
  {B}yzantine fault tolerance.
\newblock \emph{arXiv preprint arXiv:2511.10400}, 2025.

\bibitem[Zhou et~al.(2025)Zhou, Wang, and Yang]{JZ-LW-XY:25}
Zhou, J., Wang, L., and Yang, X.
\newblock {GUARDIAN}: Safeguarding {LLM} multi-agent collaborations with
  temporal graph modeling.
\newblock In \emph{Advances in Neural Information Processing Systems},
  volume~38, pp.\  7973--8001. Curran Associates, Inc., 2025.
\newblock \doi{10.52202/085713-0272}.

\end{thebibliography}
}

\end{document}